\documentclass[conference]{IEEEtran}
\IEEEoverridecommandlockouts 

\usepackage{cite}
\usepackage{amsmath,amssymb,amsfonts}
\usepackage{algorithmic}
\usepackage{graphicx}
\usepackage{textcomp}
\usepackage{xcolor}
\usepackage{booktabs}
\usepackage{siunitx}
\usepackage{hyperref}

\usepackage{multirow}

\usepackage{xcolor}
\definecolor{myorangered}{RGB}{210, 106, 80}   
\definecolor{mymustard}{RGB}{249, 204, 100}   
\definecolor{mygray}{RGB}{153, 153, 153}     

\makeatletter
\newcommand{\linebreakand}{%
  \end{@IEEEauthorhalign}
  \hfill\mbox{}\par
  \mbox{}\hfill\begin{@IEEEauthorhalign}
}
\makeatother

\def\BibTeX{{\rm B\kern-.05em{\sc i\kern-.025em b}\kern-.08em
    T\kern-.1667em\lower.7ex\hbox{E}\kern-.125emX}}
\begin{document}

\title{FlowVQ: A Flow-based Speech Quantification and \\
Reconstruction Method for Neural Codec\\
in Speech Communication
}

\author{\IEEEauthorblockN{1\textsuperscript{st} Yifan Liao\IEEEauthorrefmark{1}\thanks{*\quad Equation contribution.}}
\IEEEauthorblockA{\textit{NERCMS, School of Computer Science,} \\
\textit{Wuhan University} \\
\textit{MiLM Plus, Xiaomi Inc.}\\
China}
\and
\IEEEauthorblockN{1\textsuperscript{st} Gang Li\IEEEauthorrefmark{1}}
\IEEEauthorblockA{\textit{MiLM Plus, Xiaomi Inc.} \\
China}
\and
\IEEEauthorblockN{3\textsuperscript{rd} Chenyu Liu}
\IEEEauthorblockA{\textit{MiLM Plus, Xiaomi Inc.} \\
China}
\quad \linebreakand
\IEEEauthorblockN{4\textsuperscript{th} Xingwei Sun}
\IEEEauthorblockA{\textit{MiLM Plus, Xiaomi Inc.} \\
China}
\and
\IEEEauthorblockN{5\textsuperscript{th} Yadong Niu}
\IEEEauthorblockA{\textit{MiLM Plus, Xiaomi Inc.} \\
China}
\and
\IEEEauthorblockN{6\textsuperscript{th} Heinrich Dinkel}
\IEEEauthorblockA{\textit{MiLM Plus, Xiaomi Inc.} \\
China}
\linebreakand
\IEEEauthorblockN{7\textsuperscript{th} Yuhong Yang}
\IEEEauthorblockA{\textit{NERCMS, School of Computer Science,} \\
\textit{Wuhan University} \\
China}
\and
\IEEEauthorblockN{8\textsuperscript{th} Weiping Tu\IEEEauthorrefmark{2}\thanks{\dag \quad Corresponding author: tuweiping@whu.edu.cn}}
\IEEEauthorblockA{\textit{NERCMS, School of Computer Science,} \\
\textit{Wuhan University} \\
China \\
}
\and
\IEEEauthorblockN{9\textsuperscript{th} Jian Luan}
\IEEEauthorblockA{\textit{MiLM Plus, Xiaomi Inc.} \\
China}
}

\maketitle








\begin{abstract}
In speech communication, there is a longstanding trade-off between low bitrates and high speech quality, and neural speech codecs have emerged as a key technique for alleviating this conflict. 
However, mainstream codecs heavily rely on residual vector quantization (RVQ), whose stage-wise nearest-neighbor assignment inherently leads to inefficient bandwidth utilization and cumulative quantization errors.
To overcome the intrinsic limitations of RVQ, we propose FlowVQ, a generative feature-space quantization strategy that replaces the multi-layer hierarchy with synergy of a single-layer codebook and conditional flow matching (CFM).
Specifically, we design a Zipformer-based vector field estimator only conditioned on discrete primary vectors, which is subsequently optimized via masking strategies and multi-domain fine-tuning to minimize generation mismatch and ensure high acoustic fidelity. 
Serving as a plug-and-play enhancement module, FlowVQ seamlessly integrates into existing pretrained backbones, such as X-Codec and DAC.
Extensive experiments demonstrate that our approach achieves superior comprehensive performance across various objective metrics at equivalent bitrates.
Most notably, at an ultra-low bitrate of just 0.5~kbps, FlowVQ\_X-Codec achieves a UTMOS of 4.1804, surpassing both the 4~kbps full-RVQ baseline and even the ground-truth audio in perceptual listening quality.
By mitigating the perception-distortion trade-off, FlowVQ drastically reduces bandwidth consumption while delivering exceptional speech quality.
Code and models are available at \url{https://github.com/fsijphfsfhuiawe/FlowVQ}.
\end{abstract}


\begin{figure*}[t]
  \centering
  \includegraphics[width=0.9\textwidth]{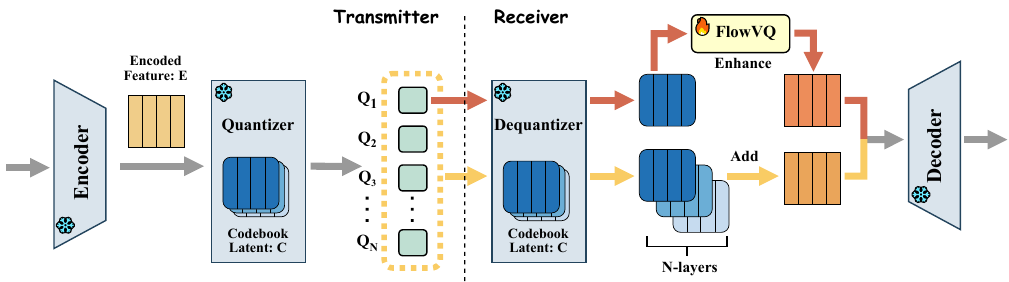}
  \caption{Overview of the proposed FlowVQ. \textcolor{mymustard}{\textbf{Mustard Yellow}} arrows highlight the conventional codec pipeline, while \textcolor{myorangered}{\textbf{Orange-Red}} lines represent FlowVQ (shared operations are in \textcolor{mygray}{\textbf{Gray}}). Receiver of FlowVQ exclusively utilizes the primary indices $Q_1$ for dequantization, bypassing subsequent RVQ layers.}
  \label{fig:overview}
\end{figure*}

\section{Introduction}


Essential for audio transmission and storage, neural speech codecs (NSC) face a fundamental bitrate-quality trade-off when compressing waveforms into discrete tokens. 
Addressing this, residual vector quantization (RVQ)~\cite{zeghidour2021soundstream} and VQ-VAE~\cite{vqvae} with adversarial training have established the standard paradigm~\cite{du2024funcodec,ren2024ticodec,ai2024apcodec}. Among prominent variants, DAC~\cite{kumar2023dac} employs GAN-based losses~\cite{gan} to achieve high-fidelity reconstruction at high compression ratios, while X-Codec~\cite{ye2025xcodec} constructs an RVQ-based acoustic autoencoder with a pretrained semantic encoder to better restore pronunciation details.

Despite reducing bitrates, RVQ-based neural codecs still suffer from inherent redundancies and architectural limitations.
The layer-wise computation of residuals progressively dilutes the information density across layers, leading to bit inefficiency, as each layer consumes the same bandwidth regardless of its actual information contribution~\cite{yang2023hificodec}.
Moreover, hierarchical quantization also accumulates quantization errors at each step, bounding the theoretical reconstruction limit.

Recent studies attempt to address these issues across three stages of the coding pipeline.
During encoding, methods like TiCodec~\cite{ren2024ticodec} and FreeCodec~\cite{freecodec} extract disentangled representations to maximize bit utilization~\cite{singlecodec, dualcodec}.
For quantization, 
MSCodec~\cite{yang2024MSCodec} and HiFiCodec~\cite{yang2023hificodec} introduce multi-scale frameworks and group-residual quantization, respectively, to alleviate the bandwidth waste typical of deep hierarchies.
Finally, during decoding, post-enhancement modules are often employed; LaDiffCodec~\cite{ladiffcodec} and FlowDec~\cite{welker2025flowdec} utilize diffusion and CFM~\cite{flowmatching} based post-filters, respectively, to restore high-fidelity acoustic details from degraded decoded outputs.

However, existing generative enhancements are typically confined to the post-decoding acoustic level (e.g., waveform or spectrogram), and none of these methods directly attempt to bridge the gap between discrete codes and continuous features induced by multi-stage RVQ.
To overcome these intrinsic drawbacks, we propose FlowVQ, a latent-space vector quantization and reconstruction method that combines CFM~\cite{flowmatching} with a single-layer vector quantizer in the feature level.
By shifting the refinement from the acoustic domain to the feature space, FlowVQ tackles the information bottleneck more fundamentally.
Inspired by generative coarse-to-fine refinement, we leverage CFM to rectify quantization discrepancies in the feature domain, enabling seamless integration into pretrained RVQ frameworks with significantly reduced bitrate.

Specifically, we adopt a Zipformer-based U-Net~\cite{zipvoice,unet} for flow matching, utilizing the discrete vectors from the primary codebook as strong conditions to constrain the generative process.
To ensure robust generation and acoustic fidelity, we incorporate masking strategies and multi-domain fine-tuning across wave and feature spaces.
By relying exclusively on the single codebook, FlowVQ drastically reduces the required bitrate while eliminating the cumulative errors of multi-stage RVQ.
Extensive experiments demonstrate that our method achieves superior comprehensive performance and exceptional perceptual quality at ultra-low bitrates compared to baselines.


Our main contributions are summarized as follows:
\begin{itemize}
    \item  A generative feature-space quantization strategy that synergizes a single-layer codebook with CFM, circumventing the redundancies of multi-stage RVQ to drastically reduce bitrate consumption.
    \item A Zipformer-based vector field estimator strongly conditioned on discrete primary codes and optimized via masking and multi-domain fine-tuning, effectively minimizing generation mismatch and ensuring high acoustic fidelity.
    \item A plug-and-play module that seamlessly enhances existing pretrained codecs, achieving superior comprehensive performance and exceptional perceptual quality.
\end{itemize}

\section{Related Work}
\subsection{Speech Codecs}

Unlike traditional parametric codecs~\cite{melp,codec2,opus} that degrade severely at ultra-low bitrates, recent neural codecs~\cite{encodec,liu2024semanticodec,sdcodec,ahn2024hilcodec} leverage vector quantization~\cite{vqvae} and end-to-end optimization to yield highly compressed discrete representations.

While recent advances include finite scalar (FSQ)~\cite{lfsc,simplespeech,parker2024scaling}, single vector (SVQ)~\cite{xin2024bigcodec,wu2024ts3,ji2024wavtokenizer}, and group vector quantization (GVQ)~\cite{yang2023hificodec,facodec,li2024tfnet}, RVQ remains the dominant approach. 
By hierarchically capturing successive residual errors, RVQ optimally balances codebook capacity and complexity. This enables high-fidelity reconstruction at extremely low bitrates, making RVQ fundamental to both speech coding and discrete token extraction for downstream generative tasks like TTS.

As a universal plug-in for RVQ-based codecs, we evaluate FlowVQ on DAC (a standard VQ-VAE benchmark) and X-Codec (a complex semantic-acoustic model) to validate its feasibility and robust generalizability across diverse architectures.

\subsection{Conditional Flow Matching (CFM)}
CFM has emerged as a transformative paradigm. 
By utilizing a simulation-free objective to train flows along prescribed probability paths, it enables straighter trajectories, thereby significantly improving sampling efficiency and generation quality.
As a result, CFM has seen widespread adoption in downstream applications like text-to-speech (TTS)~\cite{guo2024voiceflow,chen2025f5,mehta2024matcha} and speech enhancement (SE)~\cite{lee2025flowse}.

However, applying generative methods to speech coding is hindered by stringent fidelity and real-time requirements.
Their inherent stochasticity causes perceptual inconsistencies or ``detail drift'' during high-resolution reconstruction, compromising stable decoding.
Furthermore, balancing model size for lightweight edge deployment with fine-grained detail recovery remains challenging.

To resolve uncertainty in high-resolution prediction, reversible inverse processes require strong conditioning~\cite{qin2025reversing}.
For instance, FlowDec~\cite{welker2025flowdec} applies a CFM-based post-filter conditioned on distorted waveforms.
Similarly, LaDiffCodec~\cite{ladiffcodec} reconstructs speech using a diffusion module conditioned on up-sampled discrete latents.

Our approach diverges from these methodologies by directly targeting the intrinsic redundancy of multi-stage quantization. 
Rather than relying on the cumbersome RVQ hierarchy, we extract only the primary codebook vectors as a robust, high-density condition for flow matching. 
Consequently, our framework offers streamlined training and exceptional portability across pretrained codecs.

\section{Method}
\subsection{Workflow Overview}
\label{subsec:Overview}

Figure~\ref{fig:overview} compares the conventional RVQ codec (yellow arrows) with our proposed FlowVQ (orange-red arrows).
While conventional codecs transmit all $N$ layers of RVQ indices, FlowVQ transmits only the primary indices $Q_1$, reducing the bitrate to $1/N$. 
At the receiver, rather than summing $N$ vectors, FlowVQ directly enhances the primary vector $C_1$ to yield a refined latent representation $E_{\text{FlowVQ}}$ for audio decoding. 

During both training and inference, FlowVQ utilizes deterministic primary vectors to condition the vector field generation. Operating strictly in the latent space with a completely frozen codec backbone, FlowVQ serves as a plug-and-play enhancement module for various pretrained RVQ-based codecs, regardless of their underlying architectures. Furthermore, by performing generative enhancement at the latent representation level, our method improves noise robustness and achieves an optimal balance between communication efficiency and high-fidelity reconstruction.

\begin{figure}[t]
  \centering
  \includegraphics[width=0.6\linewidth]{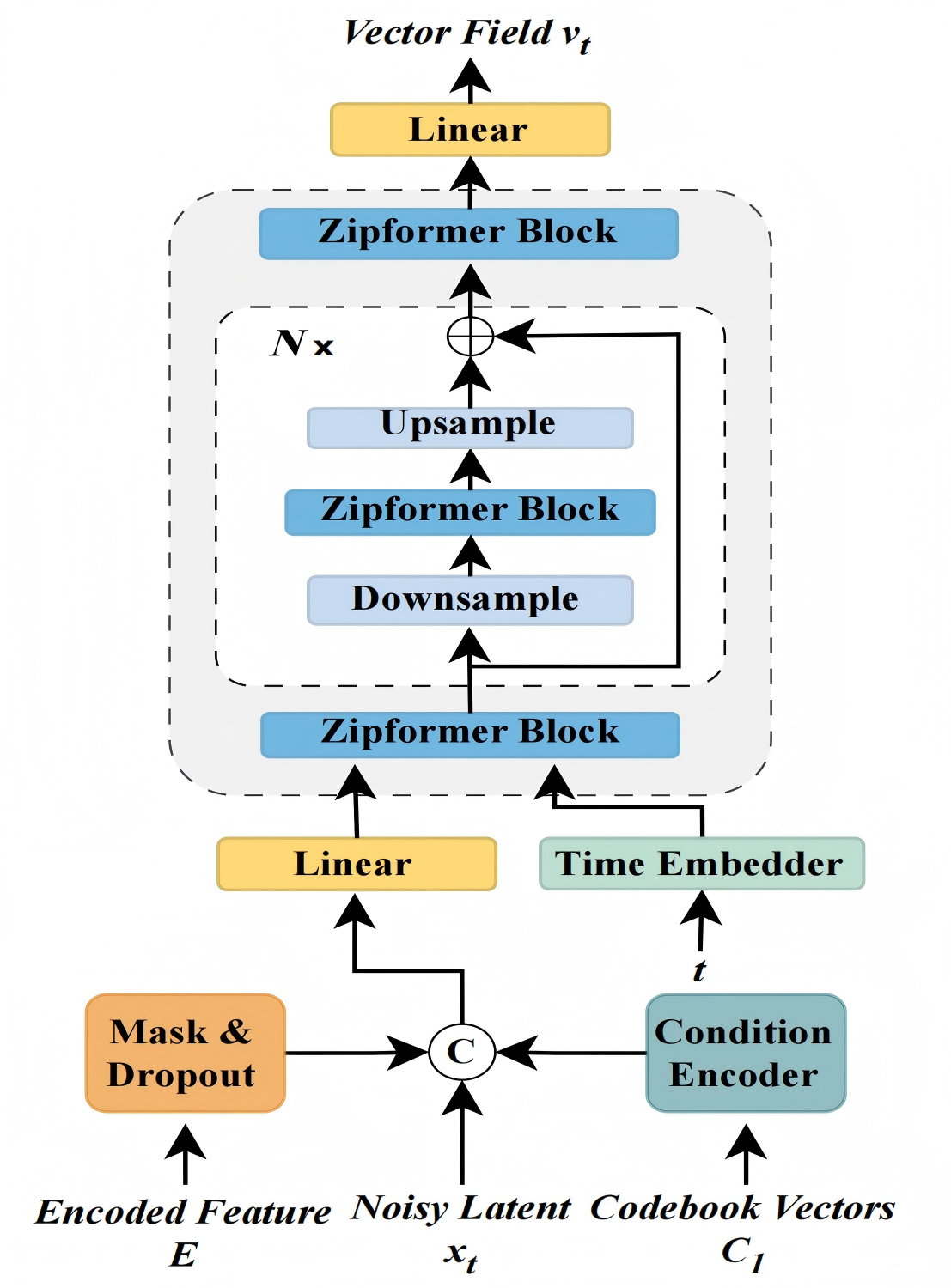}
  \caption{Vector field estimator architecture, predicting $v_t$ given the time step $t$ and the concatenation of $E$, $x_t$, and $C_1$.}
  \label{fig:model}
\end{figure}


\subsection{Continuous Feature Generation via CFM}

As discussed in Section~\ref{subsec:Overview}, we aim to reconstruct the lossless continuous feature $E$ from the discrete codebook vector $C_1$. 
To achieve this, we employ CFM with an optimal transport (OT) formulation.
Instead of directly fitting complex distributions, OT-CFM constructs a conditional probability path that linearly interpolates between source Gaussian noise $x_0 \sim \mathcal{N}(0, I)$ and the target sample $x_1 = E$:
\begin{equation}
\scalebox{0.89}{$
x_t = (1-t)x_0 + t x_1
$}
\end{equation}
Under this linear formulation, the ground-truth vector field simplifies to a constant directional vector $(x_1 - x_0)$. 
Consequently, the vector field estimator $v_t$ is trained via a straightforward regression objective:
\begin{equation}
\scalebox{0.89}{$
\mathcal{L}_{CFM}(\theta) = \mathbb{E}_{t, x_0, x_1} \left\| v_t(x_t; \theta) - (x_1 - x_0) \right\|^2
$}
\end{equation}
As illustrated in Figure~\ref{fig:model}, we condition the estimator $v_t$ on the discrete vector $C_1$. 
The backbone adopts a U-Net-style Zipformer~\cite{zipformer,zipvoice} architecture. 
Specifically, the concatenated inputs—comprising the condition $C_1$, the noisy latent $x_t$, the masked encoded feature $E$, and the time step $t$—are processed through a series of residual CNN-Transformer blocks. 
This design efficiently captures both fine-grained local patterns and global long-range dependencies while minimizing computational overhead.

\begin{table*}[ht]
\centering
\renewcommand{\arraystretch}{1.2}
  \caption{Objective performances on LibriSpeech test set and Seed-TTS-Eval dataset. For both X-Codec and DAC, ``\_prime'' and ``\_full'' indicate decoding via the single primary codebook and all codebooks, respectively. $\uparrow$ / $\downarrow$ indicates higher / lower is better.}
  \label{tab:model_evaluation}
  \begin{tabular}{l c c c c c c c c c}
    \toprule[1.2pt]
    \textbf{Model} & \textbf{Bitrate(kbps)} & \textbf{UTMOS$\uparrow$} & \textbf{DNSMOS$\uparrow$} & \textbf{PESQ$\uparrow$} & \textbf{STOI$\uparrow$} & \textbf{fwSNR(dB)$\uparrow$} & \textbf{WARP-Q$\downarrow$} & \textbf{SECS$\uparrow$} & \textbf{WER(\%)$\downarrow$} \\
    \midrule[0.6pt]
    Ground Truth    & \textbackslash{} & 3.9224 & 3.5574 & - & - & - & - & - & - \\
    Encodec        & 1 & 2.3707 & 3.4128 & 1.5474 & 0.8270 & 8.4522 & 2.7186 & 0.5539 & 18.4060 \\
    Ticodec        & 0.5 & 3.0531 & 3.6661 & 1.5131 & 0.8250 & 7.9529 & 2.6510 & 0.5766 & 15.6048 \\
    \midrule
    X-Codec\_full        & 4 & 4.0084 & 3.6597 & 2.6872 & 0.8806 & 10.5735 & 1.8368 & 0.9396 & 2.8603 \\
    X-Codec\_prime& 0.5 & 3.7730 & 3.6508 & 1.6523 & 0.8304 & 8.4715 & 2.4601 & 0.6119 & 4.4429 \\
    \textbf{FlowVQ\_X-Codec} & 0.5 & 4.1804 & 3.6777 & 1.8305 & 0.8485 & 8.8788 & 2.3032 & 0.7004 & 4.1417 \\
    \midrule[0.6pt]
    DAC\_full      & 6 & 3.8535 & 3.6069 & 3.0366 & 0.9721 & 14.1675 & 1.4464 & 0.9639 & 2.7163 \\
    DAC\_prime    & 0.5 & 1.2886 & 2.2231 & 1.2213 & 0.7351 & 6.3997 & 2.8067 & 0.3332 & 16.0839 \\
    \textbf{FlowVQ\_DAC} & 0.5 & 2.4153 & 3.2728 & 1.3275 & 0.7743 & 7.6642 & 2.5264 & 0.5616 & 12.5330 \\
    \bottomrule[1.2pt]
  \end{tabular}
\end{table*}

\subsection{Correcting the Reverse Process (CRP)}

To precisely align with ground-truth features and enhance perceptual quality, we fine-tune the model using the correcting the reverse process (CRP)~\cite{crp} strategy.
Specifically, we design a series of loss functions in both the feature and audio spaces. By retaining the computation graph during the final sampling step to allow gradient backpropagation, we directly update the model weights, thereby achieving end-to-end objective optimization for the entire network architecture.

To avoid the prohibitive memory cost of backpropagation through time (BPTT) during the N-step ODE generation, CRP employs a stop-gradient operator $sg(\cdot)$ on all but the final step. Given the penultimate state $x_{N-1}$, the predicted latent $\hat{E}$ is:
\begin{equation}
\scalebox{0.89}{$
\hat{\mathbf{E}} = \text{sg}(\mathbf{x}_{N-1}) + v_\theta(\text{sg}(\mathbf{x}_{N-1}), \mathbf{c}, t_{N-1}) \Delta t_N
$}
\end{equation}
Thus, the computation graph relies solely on the final network evaluation. We try to optimize this prediction jointly in the feature and audio spaces.

\paragraph{Feature Space Loss} To align the predicted sequence $\hat{\mathbf{E}}$ with the ground-truth $\mathbf{E}$ (length $T$), we compute the mean squared error (MSE) and Cosine Similarity losses:
\begin{equation}
\scalebox{0.89}{$
\mathcal{L}_{\text{feat-MSE}} = \frac{1}{T} \sum_{k=1}^{T} \|\hat{\mathbf{e}}_{k} - \mathbf{e}_{k}\|_2^2
$}
\end{equation}
\begin{equation}
\scalebox{0.89}{$
\mathcal{L}_{\text{feat-cos}} = 1 - \frac{1}{T} \sum_{k=1}^{T} \frac{\hat{\mathbf{e}}_{k}^\top \mathbf{e}_{k}}{\|\hat{\mathbf{e}}_{k}\|_2 \|\mathbf{e}_{k}\|_2}
$}
\end{equation}
where $\hat{\mathbf{e}}_{k}$ and $\mathbf{e}_{k}$ represent the $k$-th frame in the respective feature sequences. The MSE loss aims to directly constrain the absolute error between the predictions and the ground-truth targets, while the cosine constraint effectively prevents directional shifts in feature vectors when aligning high-dimensional latent variables.

\paragraph{Hybrid Audio Perceptual Loss} Inspired by robust speech enhancement~\cite{babaev2024finally}, we constrain the decoded waveform $\hat{\mathbf{s}}$ and its complex STFT spectrogram $\hat{X}$ using a hybrid loss. It combines a negative SI-SNR loss ($\mathcal{L}_{\text{SI-SNR}}$), a power-compressed magnitude loss ($\mathcal{L}_{\text{mag}}$), and a power-compressed real/imaginary spectrum loss ($\mathcal{L}_{\text{RI}}$):
\begin{gather}
\resizebox{0.9\columnwidth}{!}{$
\mathcal{L}_{\text{SI-SNR}}(\hat{\mathbf{s}}, \mathbf{s}) = -10 \log_{10} \left( \frac{\|\mathbf{s}_{\text{target}}\|^2}{\|\hat{\mathbf{s}} - \mathbf{s}_{\text{target}}\|^2} \right), \quad \mathbf{s}_{\text{target}} = \frac{\langle \hat{\mathbf{s}}, \mathbf{s} \rangle \mathbf{s}}{\|\mathbf{s}\|^2}
$} \\[1ex]
\scalebox{0.89}{$
\mathcal{L}_{\text{mag}}(\hat{X}, X) = \text{MSE}(|\hat{X}|^{0.3}, |X|^{0.3})
$} \\[1ex]
\resizebox{0.9\columnwidth}{!}{$
\mathcal{L}_{\text{RI}}(\hat{X}, X) = \text{MSE}\left(\frac{\hat{X}_r}{|\hat{X}|^{0.7}}, \frac{X_r}{|X|^{0.7}}\right) + \text{MSE}\left(\frac{\hat{X}_i}{|\hat{X}|^{0.7}}, \frac{X_i}{|X|^{0.7}}\right).
$}
\end{gather}
Section~\ref{crp_discussion} provides ablation studies on these objectives.

\subsection{Target Dropout Mechanism}
To bridge the train-inference distribution gap and prevent the model from bypassing the primary condition $C_1$, we devise a training strategy using half-sequence masking and global target dropout. Specifically, when providing the ground-truth feature $\mathbf{E}$ as a context, we mask either its first (55\% probability) or second half (45\%). To prevent the network from exploiting temporal continuity via unmasked contexts, an additional global dropout (probability $\rho$) zeroes out $\mathbf{E}$ entirely. The flow-matching loss $\mathcal{L}_{\text{CFM}}$ is computed exclusively within these masked regions, effectively eliminating context-copying shortcuts. During inference, this target context is completely zeroed out, ensuring $\hat{\mathbf{E}}$ is reconstructed solely from the discrete indices (analyzed in Section~\ref{dropout_discussion}).




\section{Experimental Setup}

\subsection{Implementing Details}

To validate the broad applicability, we evaluate FlowVQ on X-Codec\footnote{X-Codec: \href{https://github.com/zhenye234/xcodec}{Code (GitHub)} \textbar{} \href{https://huggingface.co/hf-audio/xcodec-hubert-librispeech}{Weights (HF)}} and DAC\footnote{DAC: \href{https://github.com/descriptinc/descript-audio-codec}{Code (GitHub)} \textbar{} \href{https://github.com/descriptinc/descript-audio-codec/releases/download/0.0.5/weights_16khz.pth}{Weights (v0.0.5)}}.
As a post-enhancement module, FlowVQ requires no codec retraining.
Note that the operating bitrate is deterministic at inference, fixed by the pre-trained primary codebook capacity and encoder downsampling factor.

Training proceeds in two stages (CFM training and CRP fine-tuning) using $\sim$1,600 hours of high-quality data curated primarily from the LibriSpeech~\cite{librispeech} and 2022 Deep Noise Suppression Challenge~\cite{dns}, along with supplemental public corpora including VCTK~\cite{vctk}, Hi-Fi TTS~\cite{hifitts}, and LJSpeech~\cite{ljspeech}. All utterances are resampled to 16~kHz. 

In the first stage, optimization is performed using ScaledAdam and an Eden scheduler with dynamic batching, incorporating learning rate warm-up and polynomial decay.
For CRP fine-tuning, we use AdamW with an exponential decay scheduler. 
During inference, we employ a 15-step Euler ODE solver with a classifier-free guidance scale of 0.5. 
To prevent information bottlenecks, the model dimension is aligned with the codebook embeddings. 
Streamlining the base Zipformer yields a compact 191M-parameter overall architecture.

\subsection{Evaluation Metrics}

The LibriSpeech \texttt{test-clean} subset (2620 utterances) and the Seed-TTS-Eval~\cite{anastassiou2024seed} \texttt{en/wavs} dataset (1092 ground-truth utterances resampled to 16 kHz) are adopted as our primary evaluation corpora.

We employ a comprehensive set of objective metrics: UTMOS~\cite{UTMOS} alongside DNSMOS~\cite{DNSMOS} to approximate human perceptual evaluation of naturalness; PESQ~\cite{PESQ} and STOI~\cite{STOI} for fundamental speech quality and intelligibility; and fwSNR~\cite{fwSNR} and WARP-Q~\cite{WARPQ} for assessing signal distortion and perceptual acoustic quality.

For the subjective evaluation, we conduct a listening test following the established MUSHRA (Multiple Stimuli with Hidden Reference and Anchor)~\cite{mushraseries2014method} protocol to compare our approach against the baselines. The test involves 14 participants who evaluate 20 speech samples randomly selected from the evaluation set. The Speex model~\cite{valin2007speex} operating at 16~kHz and 3~kbps\footnote{\href{https://github.com/OxideAV/oxideav-speex}{GitHub: OxideAV/oxideav-speex}} is adopted as the low anchor.

Additionally, to evaluate linguistic consistency, we compute the Word Error Rate (WER) following~\cite{anastassiou2024seed}. For speaker similarity (SPK-SIM), we calculate the Speaker Encoder Cosine Similarity (SECS)~\cite{secsCasanova2021}, defined as the cosine similarity between generated and reference audio embeddings extracted via a pre-trained GE2E model~\cite{GE2EWan2018}. 
All metrics use full test sets except WER, which excludes Seed-TTS-Eval utterances lacking transcripts, yielding 1088 samples listed in \texttt{en/meta.lst}.

\section{Experimental Results}

\subsection{Main Results}
Table~\ref{tab:model_evaluation} compares FlowVQ against baselines, incorporating 1~kbps Encodec\footnote{\href{https://huggingface.co/Dongchao/AcademiCodec/blob/main/encodec_16k_320d.pth}{HF: AcademiCodec/encodec\_16k\_320d.pth}} and a matched 0.5~kbps TiCodec\footnote{\href{https://huggingface.co/y-ren16/TiCodec/tree/main/logs_conv_only/logs_convonly_Lib_1g1r_cos_from_head}{HF: TiCodec (0.5~kbps ckpt)}}. Results validate our paradigm's generality: replacing deep hierarchical quantization with feature-space generative refinement yields superior comprehensive performance and perceptual quality at ultra-low bitrates.

Notably, operating at an extreme bitrate of just 0.5~kbps, FlowVQ\_X-Codec achieves excellent perceptual quality (e.g., UTMOS and DNSMOS) that remarkably surpasses not only its prime baseline but also the 4~kbps X-Codec\_full and even the ground truth.
This indicates that our generative process introduces a subtle denoising effect inherently beneficial to non-intrusive evaluations.
More importantly, while generative codecs inherently trade exact waveform matching (e.g., PESQ, SECS) for perceptual naturalness compared to high-bitrate full-RVQ representations, FlowVQ effectively mitigates this perception-distortion trade-off at equivalent ultra-low bitrates.
Furthermore, conditional flow matching robustly preserves crucial semantic and speaker cues despite severe quantization.
This is clearly evidenced by a drastic reduction in WER from 18.41\% (Encodec) down to 4.14\%, alongside consistent improvements in speaker similarity across all model variants.

\begin{figure}[t]
  \centering
  \includegraphics[width=\linewidth]{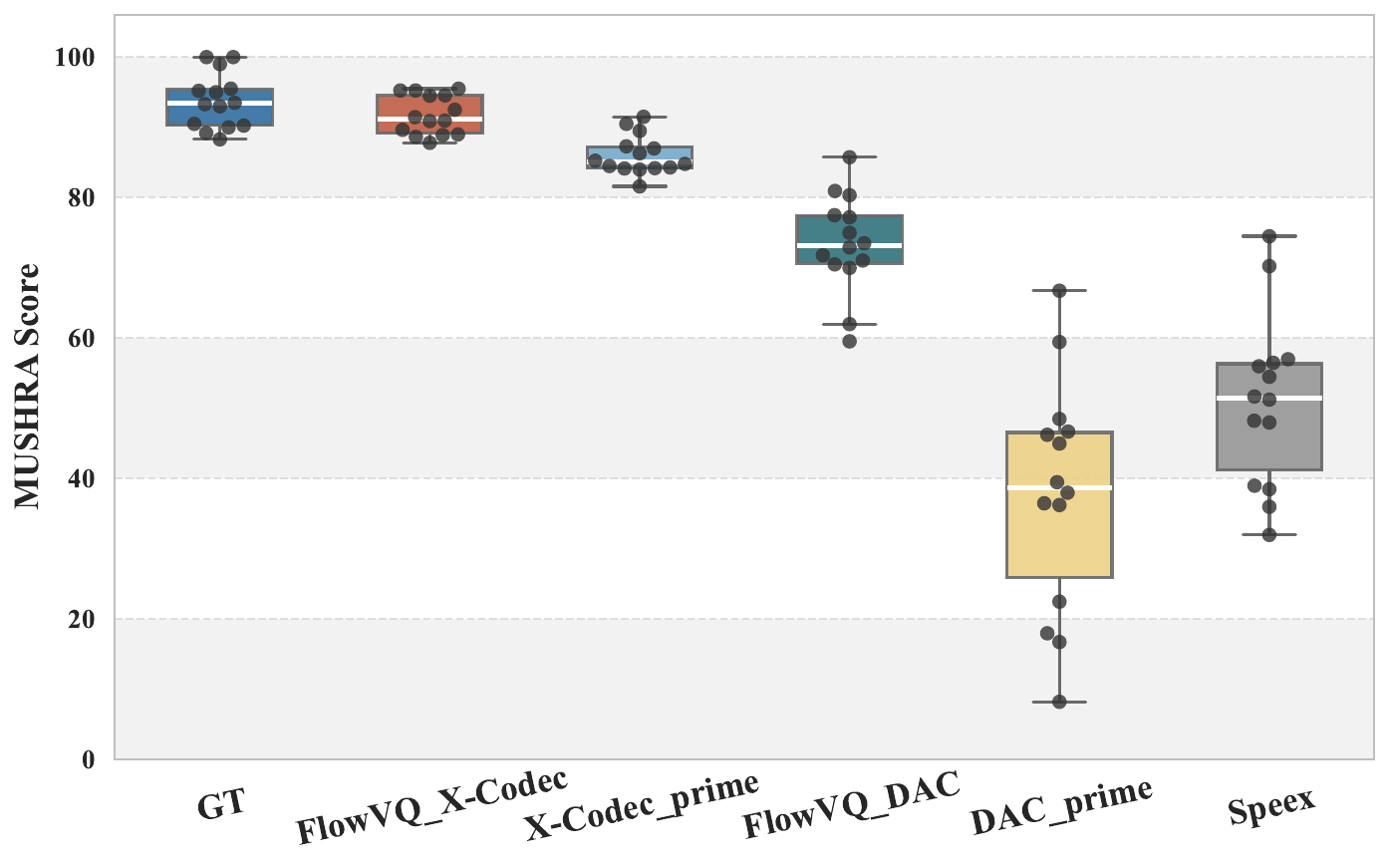}
  \caption{Subjective evaluation results using MUSHRA methodology.}
  \label{fig:mushra}
\end{figure}
\subsection{MUSHRA Subjective Test}

Figure~\ref{fig:mushra} illustrates the subjective MUSHRA evaluation results.
A Wilcoxon signed-rank test~\cite{wilcoxon1945individual} confirms that FlowVQ achieves statistically significant perceptual improvements over both prime baselines ($p < 0.001$).

Specifically, FlowVQ\_X-Codec yields a compact distribution with a median score of $\approx$91, closely matching the ground truth and substantially outperforming X-Codec\_prime ($\approx$85).
The gains are even more pronounced within the DAC architecture: FlowVQ\_DAC increases the median score from a highly unstable $\approx$39 (far below the 3~kbps Speex anchor) to $\approx$74, while markedly reducing variance and outliers.
Highly aligning with our objective metrics, these findings confirm that the FlowVQ paradigm enables robust, high-fidelity speech reconstruction at ultra-low bitrates.


\subsection{Discussion on CRP}
\label{crp_discussion}


\begin{table*}[ht]
\centering
\renewcommand{\arraystretch}{1.4}
  \caption{Comparison of different dropout ratios evaluated on the LibriSpeech and Seed-TTS-Eval datasets. The bolded numbers represent the best average scores across datasets. All metrics are derived from models after the first-stage training.}
  \label{tab:dropout_evaluation}
  \resizebox{\textwidth}{!}{
  \setlength{\tabcolsep}{3pt}
  \begin{tabular}{c c c c c c c c c c c c c c c c c}
    \toprule[1.2pt]
    \multirow{2}{*}{\textbf{Ratio}} & \multicolumn{2}{c}{\textbf{UTMOS$\uparrow$}} & \multicolumn{2}{c}{\textbf{DNSMOS$\uparrow$}} & \multicolumn{2}{c}{\textbf{PESQ$\uparrow$}} & \multicolumn{2}{c}{\textbf{STOI$\uparrow$}} & \multicolumn{2}{c}{\textbf{fwSNR(dB)$\uparrow$}} & \multicolumn{2}{c}{\textbf{WARP-Q$\downarrow$}} & \multicolumn{2}{c}{\textbf{SECS$\uparrow$}} & \multicolumn{2}{c}{\textbf{WER(\%)$\downarrow$}} \\
    \cmidrule(lr){2-3} \cmidrule(lr){4-5} \cmidrule(lr){6-7} \cmidrule(lr){8-9} \cmidrule(lr){10-11} \cmidrule(lr){12-13} \cmidrule(lr){14-15} \cmidrule(lr){16-17}
    & LibriSpeech& Seed-TTS & LibriSpeech& Seed-TTS & LibriSpeech& Seed-TTS & LibriSpeech& Seed-TTS & LibriSpeech& Seed-TTS & LibriSpeech& Seed-TTS & LibriSpeech& Seed-TTS & LibriSpeech& Seed-TTS \\
    \midrule[1.0pt]
    
    \multirow{2}{*}{\textbf{0.5}} 
    & \multicolumn{2}{c}{\textbf{4.0663}} & \multicolumn{2}{c}{3.6764} & \multicolumn{2}{c}{\textbf{1.6358}} & \multicolumn{2}{c}{\textbf{0.8323}} & \multicolumn{2}{c}{7.9657} & \multicolumn{2}{c}{\textbf{2.3920}} & \multicolumn{2}{c}{\textbf{0.6022}} & \multicolumn{2}{c}{\textbf{4.5003}} \\
    \cmidrule[0.1pt](l{21pt}r{21pt}){2-3} \cmidrule[0.1pt](l{21pt}r{21pt}){4-5} \cmidrule[0.1pt](l{21pt}r{21pt}){6-7} \cmidrule[0.1pt](l{21pt}r{21pt}){8-9} \cmidrule[0.1pt](l{21pt}r{21pt}){10-11} \cmidrule[0.1pt](l{21pt}r{21pt}){12-13} \cmidrule[0.1pt](l{21pt}r{21pt}){14-15} \cmidrule[0.1pt](l{21pt}r{21pt}){16-17}
    & 4.1451 & 3.8772 & 3.7054 & 3.6069 & 1.6933 & 1.4979 & 0.8385 & 0.8174 & 8.1923 & 7.4221 & 2.3296 & 2.5417 & 0.6211 & 0.5569 & 4.3937 & 4.7569 \\
    \midrule[0.6pt]
    
    \multirow{2}{*}{\textbf{0.2}} 
    & \multicolumn{2}{c}{4.0657} & \multicolumn{2}{c}{\textbf{3.6851}} & \multicolumn{2}{c}{1.5943} & \multicolumn{2}{c}{0.8293} & \multicolumn{2}{c}{\textbf{8.0338}} & \multicolumn{2}{c}{2.4290} & \multicolumn{2}{c}{0.5897} & \multicolumn{2}{c}{4.5175} \\
    \cmidrule[0.1pt](l{21pt}r{21pt}){2-3} \cmidrule[0.1pt](l{21pt}r{21pt}){4-5} \cmidrule[0.1pt](l{21pt}r{21pt}){6-7} \cmidrule[0.1pt](l{21pt}r{21pt}){8-9} \cmidrule[0.1pt](l{21pt}r{21pt}){10-11} \cmidrule[0.1pt](l{21pt}r{21pt}){12-13} \cmidrule[0.1pt](l{21pt}r{21pt}){14-15} \cmidrule[0.1pt](l{21pt}r{21pt}){16-17}
    & 4.1440 & 3.8779 & 3.7145 & 3.6146 & 1.6519 & 1.456 & 0.8356 & 0.8141 & 8.2876 & 7.4251 & 2.3644 & 2.5841 & 0.6179 & 0.5222 & 4.5377 & 4.4688 \\
    \midrule[0.6pt]
    
    \multirow{2}{*}{\textbf{0.8}} 
    & \multicolumn{2}{c}{4.0336} & \multicolumn{2}{c}{3.6661} & \multicolumn{2}{c}{1.5992} & \multicolumn{2}{c}{0.8279} & \multicolumn{2}{c}{7.9130} & \multicolumn{2}{c}{2.4096} & \multicolumn{2}{c}{0.5947} & \multicolumn{2}{c}{4.5343} \\
    \cmidrule[0.1pt](l{21pt}r{21pt}){2-3} \cmidrule[0.1pt](l{21pt}r{21pt}){4-5} \cmidrule[0.1pt](l{21pt}r{21pt}){6-7} \cmidrule[0.1pt](l{21pt}r{21pt}){8-9} \cmidrule[0.1pt](l{21pt}r{21pt}){10-11} \cmidrule[0.1pt](l{21pt}r{21pt}){12-13} \cmidrule[0.1pt](l{21pt}r{21pt}){14-15} \cmidrule[0.1pt](l{21pt}r{21pt}){16-17}
    & 4.1332 & 3.7948 & 3.7001 & 3.5846 & 1.6597 & 1.4541 & 0.8350 & 0.8110 & 8.1683 & 7.3004 & 2.3417 & 2.5725 & 0.6178 & 0.5392 & 4.4205 & 4.8083 \\
    
    \bottomrule[1.2pt]
  \end{tabular}
  }
\end{table*}

\paragraph{Loss Configuration}

\begin{figure}[t]
  \centering
  \includegraphics[width=\linewidth]{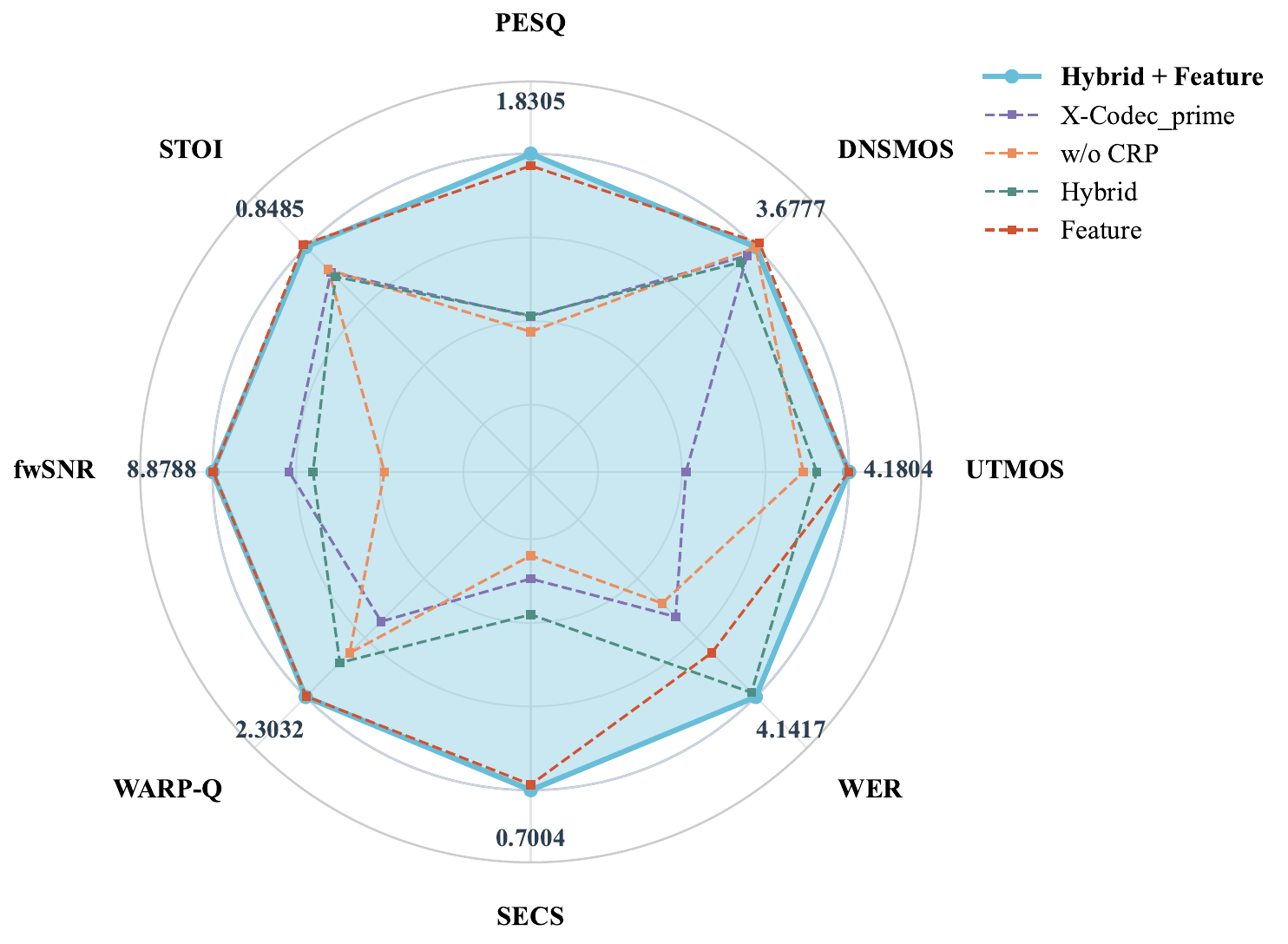}
  \caption{Performance of CRP loss configurations on X-Codec baseline. LARGER radius consistently indicates BETTER performance.}
  \label{fig:radar}
\end{figure}

Figure~\ref{fig:radar} details the ablation of CRP loss configurations.
For visual clarity, the optimal \textit{Hybrid + Feature} configuration maps to a radius of 1.0, with absolute optimal values annotated at the perimeter.
Metrics where lower is better (e.g., WER, WARP-Q) are inverted, ensuring a larger radius consistently denotes superior performance.

The \textit{Hybrid + Feature} approach achieves the most balanced performance, validating FlowVQ's core motivation: coupling feature-level generative refinement with strict acoustic constraints.
Feature-space losses ($\mathcal{L}_{\text{feat-MSE}}$ and $\mathcal{L}_{\text{feat-cos}}$) provide structural alignment to mitigate generation mismatch, while hybrid audio losses bridge discrete latents and continuous signals to suppress waveform artifacts.

Fine-tuning solely in the feature space (\textit{Feature}) effectively mitigates RVQ truncation errors, yielding a closely matched profile with marginal STOI and DNSMOS gains.
However, its slight PESQ contraction reveals that pure latent alignment leaves residual acoustic deviations requiring direct waveform supervision.
Conversely, the \textit{Hybrid}-only configuration severely underperforms across objective fidelity metrics (PESQ, fwSNR, STOI).
This stark contrast demonstrates that relying exclusively on post-decoding acoustic losses is suboptimal without explicit latent guidance, reaffirming the necessity of combining both constraints.

\paragraph{ODE Process Analysis} 

\begin{figure}[t]
  \centering
  \includegraphics[width=\linewidth]{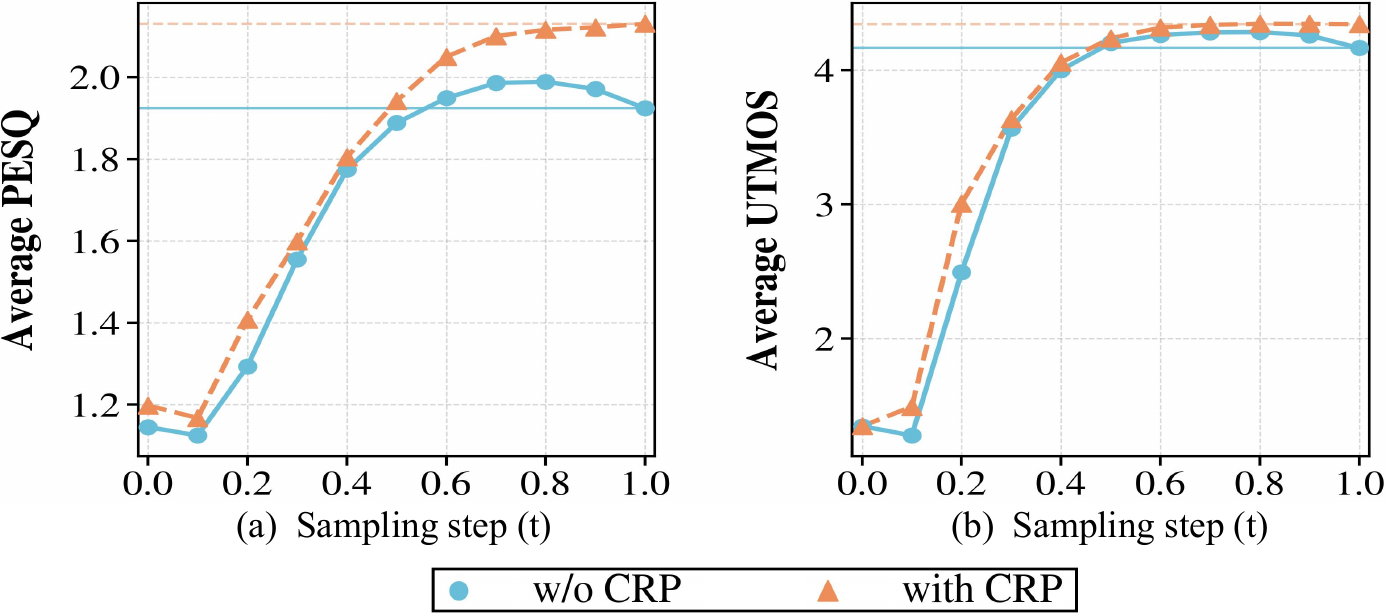}
  \caption{Audio quality evolution across sampling timesteps $t$, showing average (a) PESQ and (b) UTMOS over 100 test samples. Baseline (w/o CRP) and proposed (w/ CRP) models are denoted by solid blue (circles) and dashed orange (triangles) lines, respectively.}
  \label{fig:crp}
\end{figure}

Figure~\ref{fig:crp} tracks the evolution of audio quality across the ODE sampling trajectory.
Although CRP fine-tuning explicitly penalizes only the final timestep, it effectively calibrates the entire vector field.
Consequently, the CRP model consistently outperforms the baseline across all intermediate timesteps ($t \in [0.1, 0.9]$), keeping the trajectory closer to the true data manifold.


Furthermore, during the later stages of generation ($t > 0.7$), the baseline exhibits noticeable saturation followed by metric degradation.
In contrast, the CRP trajectory smoothly converges to a stable, superior peak without late-stage performance drops.
This confirms that CRP robustly constrains the model toward accurate reconstruction, effectively mitigating the trajectory drift inherent in the unregularized baseline.

\subsection{Analysis of Target Dropout Mechanism}
\label{dropout_discussion}

To evaluate the target dropout strategy, we ablate global dropout ratios (0.2, 0.5, 0.8) on the X-Codec baseline, evaluating models exclusively after the first training stage to isolate this effect.

As shown in Table~\ref{tab:dropout_evaluation}, a dropout ratio of 0.5 achieves the most robust overall performance, securing optimal average scores across the majority of perceptual and objective metrics, notably UTMOS, PESQ, and WER.
While a lower ratio (0.2) yields marginal gains in DNSMOS and fwSNR, it risks inducing an over-reliance on local residual features, thereby compromising broader objective reconstruction accuracy.
Conversely, an excessive dropout ratio (0.8) severely masks crucial reference information, destabilizing the generative trajectory by unnecessarily exacerbating the learning burden.
Ultimately, maintaining the target dropout ratio at 0.5 strikes the dynamic balance between acoustic fidelity and generative stability.

\subsection{Qualitative Spectrogram Comparison}
\begin{figure}[t]
  \centering
  \includegraphics[width=0.9\linewidth]{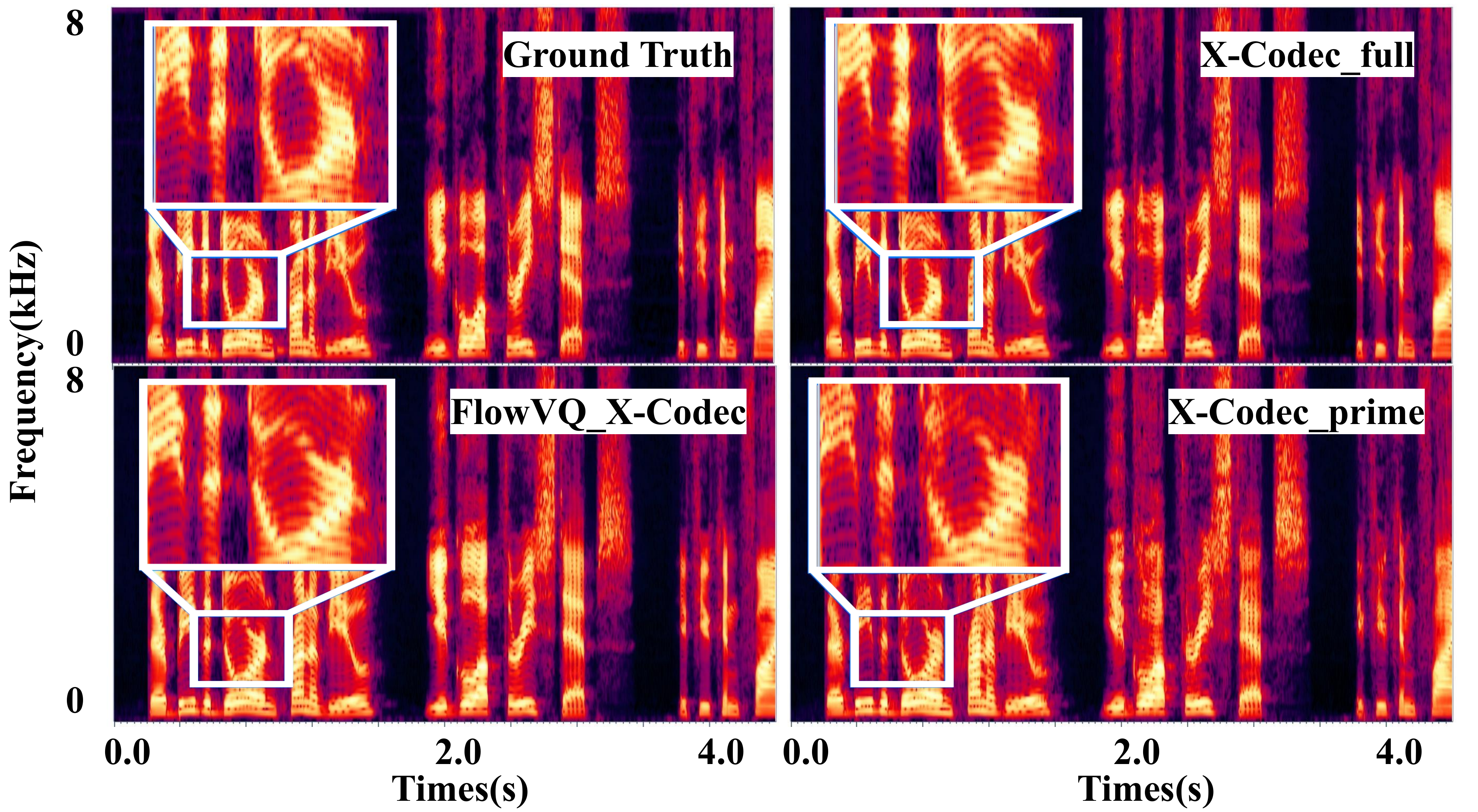}
  \caption{Spectrogram comparison (4~s, 16~kHz). Zoomed-in white boxes magnify fine-grained low-frequency details across evaluated systems.}
  \label{fig:mel}
\end{figure}

Figure~\ref{fig:mel} presents a qualitative spectrogram comparison. 
In the zoomed-in regions, it can be observed that although the speech reconstructed by the single-codebook baseline (\text{X-Codec\_prime}) preserves the basic spectral envelope, it suffers from severe harmonic blurring and coarse structural artifacts in the low-frequency bands.
In contrast, FlowVQ\_X-Codec effectively restores fine-grained harmonic details, closely matching the ground truth.
Although continuous generative models inevitably introduce slight temporal-spectral shifts (which bounds alignment-sensitive metrics like PESQ), FlowVQ successfully eliminates structural distortions, translating directly to significant leaps in subjective perception (e.g., MUSHRA, UTMOS).

\section{Conclusion and Future Work}
We present FlowVQ, a framework coupling a single-layer codebook with conditional flow matching to overcome multi-layer RVQ redundancies and effectively bridge the discrete-to-continuous feature gap.
Stabilized by Zipformer and CRP fine-tuning, our approach directly addresses the instability typically associated with continuous generative modeling.
Results confirm that replacing hierarchical discretization with continuous generative refinement eliminates cumulative quantization errors. 
By optimizing the trade-off between exact reconstruction fidelity and perceptual quality, FlowVQ delivers significant perceptual gains and drastically reduces bitrates, establishing a highly promising paradigm for ultra-low-bitrate speech coding.

Future work will focus on advanced perceptual alignment to bridge subjective-objective evaluation gaps, alongside velocity-field distillation and consistency training to reduce ODE sampling to 1-4 steps, enabling real-time CPU decoding.
Integrating normal-to-Lombard speech conversion~\cite{lomb1,lomb2,lomb3,lomb4,lomb5,lomb6} directly into dequantization is also a potential research topic for enhancing speech intelligibility in noisy environments.

\newpage

\end{document}